\documentclass[aps,11pt,showkeys]{revtex4}
\usepackage{graphicx}
\usepackage{bm}
\usepackage{amsmath}
\usepackage{amsfonts}
\usepackage{amssymb}
\usepackage{hyperref}
\usepackage{color}
\usepackage{multirow}
\usepackage{placeins}

\newcommand{\rd}{r_{\rm d}}

\definecolor{figurechange}{rgb}{0.09,0.28,0.51}

\begin{document}

\title{A Non-Parametric Test of the Cosmic Distance Duality Relation at High-Redshift Using Artificial Neural Network
}

\author{Wen Yao$^{1}$\footnote{Co-first authors: yaow@gznu.edu.cn}, Yukang Xie$^{1}$\footnote{Co-first authors: xieyk@gznu.edu.cn} and Nan Liang$^{1}$\footnote{Corresponding author: liangn@bnu.edu.cn}}
\affiliation{$^{1}$Guizhou Key Laboratory of Advanced Computing, Guizhou Normal University, Guiyang, 550025, China}

\begin{abstract}
We present a non-parametric test of the cosmic distance duality relation (DDR) 
by using artificial neural network (ANN) reconstructions of luminosity distance  
from type Ia supernovae (SNe Ia) with 
the Dark Energy Survey (DES) Dovekie, gamma-ray bursts (GRBs) with 15 years of the Fermi-GBM compilation at high-redshift up to $z \sim 8$  and angular diameter distances from 
baryon acoustic oscillation (BAO) samples with the Sloan Digital Sky Survey (SDSS) and the Dark Energy Spectroscopy Instrument (DESI) DR2 measurements.
We use the loss combines a chi-square term based on the observational covariance 
Kullback--Leibler (KL) divergence to obtain mean reconstructions and pointwise predicted uncertainty bands in both distance sectors. 
We find significant DDR deviation within $3\sigma$ over the redshift range at 
$1.3\lesssim z\lesssim 2.5$  with DES+Fermi+DESI; whereas no significant DDR deviation within $3\sigma$ over the redshift range with DES+Fermi+SDSS.
These features motivate a careful treatment of reconstruction uncertainty and sparse angular diameter distance data when applying neural networks to model-independent DDR tests.
\end{abstract}



\maketitle

\section{Introduction}
\label{sec:introduction}
The cosmic distance duality relation (DDR), also known as Etherington's reciprocity theorem, establishes a fundamental link between the luminosity distance (LD, $D_{\rm L}$) and the angular diameter distance (ADD, $D_{\rm A}$). Originally formulated by \citet{Etherington33}, DDR can be written as
\begin{equation}
    D_{\rm L}(z)=D_{\rm A}(z)(1+z)^2 .
    \label{eq:cddr}
\end{equation}
Equivalently, possible deviations from the standard relation can be expressed by
\begin{equation}
    \eta(z) \equiv \frac{D_{\rm L}(z)}{(1+z)^2D_{\rm A}(z)} ,
    \label{eq:eta_definition}
\end{equation}
where $\eta(z)=1$ corresponds to exact validity of the DDR. This relation holds in metric theories of gravity when photons propagate along unique null geodesics and photon number is conserved \citep{Ellis07}. Its validity therefore rests on three physical assumptions: gravity is described by a metric theory, light rays follow unique null geodesics, and the photon number is conserved during propagation.
A statistically significant deviation from $\eta=1$ may then indicate unmodeled observational systematics, cosmic opacity, photon non-conservation, photon-axion conversion, non-minimal couplings in the electromagnetic sector, or more general departures from the assumptions entering Eq.~(\ref{eq:cddr}). 

The DDR can be tested with cosmological distance observations by comparing luminosity distances and angular-diameter distances  by assuming the parameterizations of values $\eta$, such as $\eta(z)=1+\eta_0 z$ or $\eta(z)=1+\eta_0 z/(1+z)$. 
Early analyses \citep{2002ApJ...581...53R,Uzan04,Bassett04,Holanda10,2012A&A...538A.131H,2011A&A...528L..14H} usually combined type Ia supernovae (SNe Ia) with angular-diameter distances inferred from galaxy clusters  \citep{Bonamente06}  through the Sunyaev-Zel'dovich effect and X-ray surface brightness, as well as other standard rulers, e.g., gas mass fractions. 
In practice, directly comparing $D_{\rm L}(z)$ and $D_{\rm A}(z)$ is difficult because different probes do not have the same redshift coverage. 
Selection criteria for a given pair of data set, e.g., $\Delta z<0.005$  \cite{Holanda10,2011ApJ...729L..14L} and $\Delta z_{\rm min}=\sigma_{z,\rm SN}+\sigma_{z,\rm cluster}$  \cite{Cao:2011fw}, have been used to avoid the corresponding bias of redshift differences.
In order to reduce redshift biases and use observational samples more efficiently, 
\citet{Liang13} introduced a new consistent method to derive SNe Ia luminosity distances at the redshifts of ADD measurements, reducing redshift mismatch without assuming a cosmological model.
Besides the interpolation methods used in \citep{Liang13},  the  binning method \citep{Meng12} and Nearest-neighbour matching \citep{Cardone12}  have also been used in DDR tests.
Recently, Gaussian-process regression (GPR) has been widely used as a flexible non-parametric tool for reconstructing cosmological functions \citep{Seikel2012}, 
which have been applied to DDR tests 
\citep{Rana:2015feb,Lin2018DDR,Zheng2020QuasarDDR,Mukherjee:2021kcu}.
With the development of deep-learning techniques, machine-learning reconstructions provide another route to model-independent DDR tests 
\citep{2021EPJC...81..903L,Tang25}.

The standard rulers provide ADD information to test DDR with SNe Ia,  including  galaxy clusters, baryon acoustic oscillation (BAO)\citep{2015PhRvD..92b3520W,BoraDesai2021,MaCorasaniti2018,Gahlaut:2025lhv}, 
time-delay lenses \citep{Tang25}, compact radio quasars \citep{Lin2018DDR,Zheng2020QuasarDDR,2025ChPhC..49j5108Y}, HII galaxies \citep{2021EPJC...81..903L,Zheng:2025cgq}.
Recent BAO measurements provide an increasingly precise route to angular-diameter-distance information \citep{Sanchez11,Menote22,Edilson18,Edilson21}.
Particularly, transverse BAO and DESI measurements \citep{DESI2} of $D_{\rm M}/\rd$ 
have motivated a series of updated DDR studies \citep{Teixeira:2025czm,Das2026DESIEtherington,Shrimankar2026DirectionalCDDR,Hu2026ClusterCDDR}.
\citet{Teixeira:2025czm} constrained phenomenological DDR-violation parameterizations using DESI and SNe Ia and discussed the impact on the $H_0$ tension and evolving dark energy.
\citet{Zheng:2025cgq} examined the impact of 2D and 3D BAO measurements with HII-galaxy observations.
\citet{Kanodia2025Megamaser} combined megamasers, DESI, and SNe Ia to examine early--late calibration in DDR tests.
\citet{Das2026DESIEtherington} constrained the Etherington relation with DESI and SNe Ia compilations to find  possible SNe Ia absolute-magnitude evolution.
\citet{Shrimankar2026DirectionalCDDR} tested directional DDR deviations with Pantheon+ and BAO data, finding no evidence for intrinsic anisotropy.

The standard candles determine LD information.
The Dark Energy Survey (DES) constrain cosmological parameters from
the sample of SN Ia discovered and measured during the full five years of  DES Supernova Program \citep{DESY5}, which consist of 1635 photometrically classified SNe Ia from the released DES five-year sample over $0.1<z<1.13$, supplemented by 194 low-redshift SNe Ia samples from historical dataset over $0.025<z<0.1$ (DES-SN5YR).
\citet{Li:2025htp} tested the DDR with SDSS and DESI measurements combined with SN data from Pantheon+ \citep{Pantheon2022} and DESY5, highlighting the role of the sound horizon and supernova calibration.
\citet{Wang2025DESIBAO} proposed a model-independent ANN-based DDR test with DES-SN5YR  and BAO observations.
Furthermore, based on a complete reanalysis of the DES five-year sample with an improved calibration solution \citep{Popovic:2025glk}, the most recent DES Dovekie sample \citep{Popovic_2026} contains 1623 photometrically confirmed SNe from DES, and 197 low-redshift SNe from other surveys.
\citet{Li_2026} constrained the metastable emergent dark energy (MEDE) model using a combined dataset of Planck CMB data and DESI DR2 from Pantheon+ \citep{Pantheon2022} and DES Dovekie \citep{Popovic_2026}.
\citet{LopezHernandez2025DESISNe} cross-checked cosmic distances from DESI and DES SNe at matched effective redshifts.

Moreover, the DDR has been tested with quasars combining luminosity distances from the UV-X-ray relation \citep{Pedrotti:2026qsk}, strong gravitational lensing and gravitational-wave information \citep{Liao2016DDR,Liao2019GWDDR}, fast radio bursts (FRBs) \citep{Fortunato2026FRBCDDR}  and combinations of distance probes \citep{Zhou2021CDD,Lima2021SGL,Qi25,2019APh...108...57Y,2024JCAP...08..007M,Xu22,He22,HolandaHighZ2017,Qi:2024acx}.
\citet{Pedrotti:2026qsk} assess whether quasars can serve as a self-sufficient probe of the DDR, combining luminosity distances from the UV-X-ray relation with angular diameter distances. 
\citet{Fortunato2026FRBCDDR} recently used localized FRBs and ANNs to reconstruct angular-diameter-distance information in a cosmological-model-independent DDR test.
\citet{Yuan:2026isl} tested the DDR using simulated strongly lensed gravitational-wave (SLGW) signals from massive binary black holes as observed by proposed space-based detector networks.
More recently,
\citet{Hu2026ClusterCDDR} combined galaxy clusters, Pantheon+ matched pairs, and DESI in a model-independent DDR analysis.
\citet{Keil:2025ysb} combined recent data with both parametrized and machine-learning approaches.
\citet{Zhang2025DESIDDRTransparency} used 
GPR and the Free-Knots Method (FKM) to test DDR and cosmic transparency with DESI DR2, Pantheon+, and CC data. 
\citet{Martinelli:2026wjp} find hints of discrepancies between those based on SNIa and those relying on CC, which might hint to a manifestation of the Hubble tension or to the breaking of assumptions such as the DDR.

Gamma-ray bursts (GRBs) are especially relevant for extending DDR tests beyond the redshift range densely covered by SNe Ia. Their extremely high intrinsic luminosities allow them to probe redshifts well above the SNe Ia regime, and the model-independent calibration strategies have been developed to avoid the circularity problem \cite{Liang2008,Liang2010,Liang2011,Gao2012,Liang2022,LZL2023,Nong2024,Wang2024,Xie2025,Zhang2025,Favale2024,Dainotti2024,Khadka_2021,Luongo2021,Luongo2025a,Luongo2025b,Cao2024,Cao2025}.
GRB data as cosmological distance indicators can be used to test DDR \citep{HolandaBusti2014GRBOpacity,FuLi2017GRBDDR,Alfano2025GRBDDR}.
\citet{FuLi2017GRBDDR} extended the test to high redshift with SNe Ia, GRBs, and strong lensing.
\citet{Wu2026RecentCDDR} used model-independent DDR tests based on the PAge parametrization \citep{Huang_2020} 
and GPR with DES Dovekie \citep{Popovic_2026}, DESI DR2, cosmic-chronometer, and A118 GRB data.
Recently, \citet{WangLiang24GRB} presented 15 years of Fermi/GBM compilation with 151 sources in the FULL sample up to $z=8.2$, 
\citet{2026JHEAp..5100534Z} constrained the phenomenological interacting dark energy (IDE) model with \emph{Fermi} GRBs \citep{WangLiang24GRB} and DESI DR2.
\citet{2026arXiv260600549M} used Fermi GRB observations \citep{WangLiang24GRB} and Pantheon+ to test whether current distance data provide evidence in favor of IDE models over $\Lambda$CDM.

On the other hand, the DDR diagnostic can also be reconstructed directly by non-parametric method from distance observations 
without imposing a fixed redshift dependence, which infer the relevant distance functions directly from the data.
\citet{Wang24} tested the DDR from the parametric and non-parametric methods 
to find no violation of the DDR, and the transverse BAO measurement can be used as a powerful tool to verify the validity of DDR in the cosmological model-independent method.
\citet{Avila2025Universe} used GPs 
to reconstruct the DDR by combining 
distance measurements from transverse BAOs  
and galaxy clusters with Pantheon+ sample and from quasar catalogs, and showed no significant deviation from the DDR within the $2\sigma$ confidence level across the redshift range explored 
even at high redshifts.
\citet{JiangWangYang2026CDDR} reconstructed $D_L$ from different SNe Ia compilations, 
the BAO distance ratio $D_M/D_H$ from SDSS and DESI, and the Hubble function $H(z)$ from CC data using two independent nonparametric
methods: GP and ANN,
and find that the CC+BAO+DES-Dovekie combination was consistent with the DDR within $1\sigma$ over most of the redshift range.

In our previous work,
\citet{LuoLiang2025NKGPR} proposed a neural-kernel Gaussian-process method for DDR reconstruction by combining Pantheon + SNe Ia data and DESI DR2.
\citet{Xie2026PDU} tested the DDR at high redshift using an ANN approach with Pantheon+ SNe Ia, Fermi GRBs \citep{WangLiang24GRB}, DESI DR2, and galaxy-scale strong gravitational lensing systems, finding consistency with the standard DDR within approximately the $2\sigma$ confidence level.
In this work, we test DDR reconstructed directly  with non-parametric method  by an ANN reconstruction of luminosity distances from DES Dovekie SNe Ia \citep{Popovic_2026} and the high-redshift Fermi GRB data from the FULL and GOLD samples \citep{WangLiang24GRB}, together with two independent BAO angular-diameter-distance from  SDSS and DESI DR2 \citep{DESI2}. 
Using each luminosity-distance reconstruction for both BAO data sets allows us to compare the resulting DDR tests and assess the impact of reconstruction uncertainty 
and high-redshift data sparsity.


\section{Data}
\label{sec:data}

\subsection{SNe Ia and GRBs}
\label{subsec:dl_data}
In this work, we adopt the most recent DES Dovekie sample \citep{Popovic_2026} and the long GRB sample at high redshift from  Fermi-GBM sample\citep{WangLiang24GRB}. We do not include SNe and GRB data from other telescopes aside from DES and Fermi-GBM, which pertains observational biases caused by intrinsic effect and detection biases for  the different sensitivities in the range of energy intervals and energy fluxes for each instrument. 


DES Dovekie sample \citep{Popovic_2026} contains 1623 photometrically confirmed SNe from DES which is based on a complete reanalysis of the DES5yr sample with an improved calibration solution \citep{Popovic:2025glk}
in the redshift range $0.07334\leq z\leq1.14418$.
From the DES Hubble-diagram catalogue, we select the 1623 and use the corresponding covariance submatrix in the ANN analysis.
Compared to the previous leading compilation of Pantheon+\citep{Pantheon2022}, this quintuples the number of high-quality $z>0.5$ SNe, which results in the tightest cosmological constraints achieved by any SN data set to date.
The distance modulus of DES Dovekie $\mu(z)=m_{B,\rm cor}-M_0$, where $m_{B,\rm cor}$ and $M_0$ are the corrected magnitude and the peak brightness of a fiducial SN Ia, which is obtained by assuming $H_0$ of $70$, and $M_0$ has been marginalized over in the DES Dovekie data \citep{Popovic_2026}.
It should be noted that the distance uncertainties of the DES SNe are renormalized by the Bayesian Estimation Applied to Multiple Species (BEAMS) probability of being SNe Ia, 
a small fraction of the SNe data points carry substantially larger uncertainties than the rest of the sample.
Following Ref.\cite{NajeraBanikDesmond2026IDL}, we exclude 82 SNe with distance-modulus uncertainties greater than $1~\mathrm{mag}$ from the DES Dovekie sample. These objects are likely contaminants, such as other supernova types.

Wang and Liang \citep{WangLiang24GRB} presented a sample of long GRBs from 15 years of the Fermi-GBM catalogue with redshift measured at $0.0785 \le z \le 8.2$. The calibration is performed with a compilation of OHD without assuming an a priori cosmological model.  The sample originates from a single catalogue, which are carefully selected to avoid large errors in the determination of luminosity parameters of the Amati relation, thus avoiding selection biases and other instrument-associated systematics.
To extend the luminosity-distance reconstruction to higher redshift, we use the distance moduli from Fermi-GBM with the FULL sample at $1.4 \leq z \leq 8.2$ and GOLD sample at $1.4 \leq z \leq 5.6$ \citep{WangLiang24GRB}.

For a source at redshift $z$, the distance modulus $\mu(z)$ is related to the luminosity distance by
\begin{equation}
    D_{\rm L}(z) = 10^{[\mu(z)-25]/5}\ {\rm Mpc}.
    \label{eq:mu_to_dl}
\end{equation}

\subsection{SDSS and DESI BAO data}
\label{subsec:da_data}

In this work, we use the angular-diameter-distance information obtained from two BAO samples. The first is SDSS 2D consisting of 16 angular BAO measurements. Fourteen of these points are from thin redshift shells in the range $0.35\leq z\leq0.63$ \cite{Menote22}, one point is at $z=2.225$ from the SDSS quasar survey \cite{Edilson18}, and one point is at $z=0.11$ from SDSS blue galaxies \cite{Edilson21}. For transverse BAO, the observed angular scale is tabulated in degrees, but the distance conversion requires radians. We therefore use
$
    \theta^{\rm rad}(z)
    =
    \frac{\pi}{180}\theta^{\rm deg}(z)
    \label{eq:theta_deg_to_rad}
$
 with the corresponding angular uncertainty
{
$
    \sigma_{\theta}^{\rm rad}(z)
    =
    \frac{\pi}{180}\sigma_{\theta}^{\rm deg}(z),
    \label{eq:sigma_theta_deg_to_rad}
$
}
and convert the angular diameter distance through
$
    D_{\rm A}(z)=\frac{\rd}{(1+z)\theta^{\rm rad}(z)},
    \label{eq:theta_bao_to_da}
$
where $\rd$ is the sound horizon at the drag epoch.
The second angular-diameter-distance sample is the DESI DR2 BAO sample 
\cite{DESI2}. These data provide measurements related to the transverse comoving distance $D_{\rm M}(z)$. We use the standard relation
\begin{equation}
    D_{\rm A}(z)=\frac{D_{\rm M}(z)}{1+z}
    \label{eq:dm_to_da}
\end{equation}
to construct the angular-diameter-distance data used by the ANN reconstruction.
The six DESI $D_{\rm M}/\rd$ points span approximately $0.51\leq z\leq2.33$. The quoted uncertainties are obtained from the corresponding diagonal elements of the DESI covariance matrix.

The BAO measurements used in the reconstruction are summarized in Table~\ref{tab:bao_data}.
\begin{table}[!htbp]
    \caption{\label{tab:bao_data}BAO measurements used to reconstruct angular diameter distances. The table gives the angular BAO scale $\theta^{\rm deg}$ for 16 SDSS measurements and the transverse comoving distance in units of the sound horizon, $D_{\rm M}/\rd$, for six DESI DR2 measurements.}
    \begin{ruledtabular}
    \begin{tabular}{cccc}
        \multicolumn{2}{c}{SDSS} & \multicolumn{2}{c}{DESI} \\
        $z$ & $\theta^{\rm deg}$ & $z$ & $D_{\rm M}/\rd$ \\
        \hline
        0.11  & $19.8\pm1.05$  & 0.510 & $13.588\pm0.168$ \\
        0.35  & $5.80\pm0.106$ & 0.706 & $17.351\pm0.180$ \\
        0.37  & $6.07\pm0.136$ & 0.934 & $21.576\pm0.162$ \\
        0.39  & $5.89\pm0.109$ & 1.321 & $27.601\pm0.325$ \\
        0.41  & $5.30\pm0.157$ & 1.484 & $30.512\pm0.764$ \\
        0.43  & $4.87\pm0.093$ & 2.330 & $38.989\pm0.532$ \\
        0.45  & $4.52\pm0.150$ & -- & -- \\
        0.47  & $4.69\pm0.131$ & -- & -- \\
        0.49  & $4.69\pm0.080$ & -- & -- \\
        0.51  & $4.65\pm0.112$ & -- & -- \\
        0.53  & $4.03\pm0.089$ & -- & -- \\
        0.55  & $3.56\pm0.078$ & -- & -- \\
        0.57  & $4.36\pm0.103$ & -- & -- \\
        0.61  & $3.78\pm0.079$ & -- & -- \\
        0.63  & $3.90\pm0.080$ & -- & -- \\
        2.225 & $1.77\pm0.31$  & -- & -- \\
    \end{tabular}
    \end{ruledtabular}
\end{table}

\section{Method}
\label{sec:methodology}

\subsection{Network architecture}
\label{subsec:ann_framework}
We reconstruct the distance functions using feed-forward ANNs with redshift as the input variable.
Following \citep{Wang2020} and \citep{Huang2025}, we adopt the $\rm RISK$ statistic to select the optimal number of hidden layers of the network:
$
\rm RISK =  \sum_{i=1}^{N} \rm BIAS^2_i + \sum_{i=1}^{N} \rm VARIANCE_i, 
$
where $N$ is the number of data points.
For each reconstruction, we retain the checkpoint with the lowest $\rm RISK$ 
without using a separate validation set.
All networks use exponential linear unit (ELU) activation functions.
We train all networks with full-batch Adam, seed 42 and zero weight decay.
We use a learning rate of $0.01$ and a maximum of 30,000 updates for each distance-modulus fit which combines the 1,541 SNe~Ia with all GRBs in the corresponding sample; and a learning rate of $0.002$ and train for 2,000 epochs for the SDSS and DESI.
Finally, we select the optimal networks with two hidden layers and 32 neurons ($[32,32]$) for DES Dovekie+FULL, DES Dovekie+GOLD and DESI or SDSS.

\subsection{Distance reconstruction and uncertainty propagation}
\label{subsec:reconstructed_distances}
In order to obtain distance reconstruction with uncertainty from observational data, \citet{Shah2024} used KL divergence as a loss function to consider the physical meaning represented by distance moduli and their uncertainty.
The KL divergence constrains the predicted pointwise standard deviations.
It acts on the distributions of the observable and imposes no prior on the network weights.
The divergence from prediction to observation is
\begin{equation}
    \begin{aligned}
    D_{\rm KL}(P_i\Vert Q_i)
    &= \frac{1}{2}\left[
    \ln\frac{\sigma_i^2}{\hat\sigma_i^2}
    + \frac{\hat\sigma_i^2+(\hat\mu_i-\mu_i)^2}{\sigma_i^2}
    -1\right].
    \end{aligned}
    \label{eq:gaussian_kl}
\end{equation}
For the distance reconstruction, the network defines a Gaussian prediction $P_i=\mathcal N(\hat\mu_i,\hat\sigma_i^2)$ at each redshift $z_i$, and the observed value and uncertainty define $Q_i=\mathcal N(\mu_i,\sigma_i^2)$. For BAO, the measured and predicted angular diameter distances replace $\mu_i$ and $\hat\mu_i$ 
in the two Gaussian distributions.

Following \citet{Huang2025} and \citet{Xie2026PDU}, we use a loss function that combines a chi-square term based on the observational covariance or variance with an analytic Gaussian Kullback--Leibler (KL) divergence. The contribution of sample $s$
to the chi-square term is
\begin{equation}
    \chi_s^2=\frac{1}{N_s}\,
    \Delta\mathbf y_s^{T}\mathbf C_s^{-1}\Delta\mathbf y_s,
    \label{eq:chi2_sample}
\end{equation}
where $\mathbf C_s$ is the observational covariance matrix. For each sample $s$, let $N_s$ denote the number of measurements and $\Delta\mathbf y_s$ the vector of residuals, with components $y_i-\hat y(z_i)$.
Here $y_i$ is the observed distance modulus for SNe~Ia and GRBs, or the BAO-derived angular diameter distance for SDSS and DESI.
For the retained SNe~Ia, we use the full covariance submatrix to account for correlations between distance moduli.
For GRBs and each BAO survey, we use a diagonal matrix with entries $\sigma_i^2$. 
We average the pointwise KL divergence within each sample,
\begin{equation}
    \mathcal L_{{\rm KL},s}=\frac{1}{N_s}
    \sum_{i=1}^{N_s} D_{\rm KL}(P_i\Vert Q_i).
    \label{eq:kl_sample}
\end{equation}
In Eq.~(\ref{eq:gaussian_kl}), the observed variance is $\sigma_i^2=(\mathbf C_s)_{ii}$.
For each network, we minimize the total loss over the set of samples $\mathcal S$ used in that fit,
\begin{equation}
    \mathcal L=\sum_{s\in\mathcal S}
    \left(\chi_s^2+\mathcal L_{{\rm KL},s}\right).
    \label{eq:total_loss}
\end{equation}
For each distance-modulus reconstruction, $\mathcal S$ contains the DES Dovekie sample and either the FULL or the GOLD GRB sample.
Each sample is normalized by its own size in Eqs.~(\ref{eq:chi2_sample}) and~(\ref{eq:kl_sample}).
For the two independent $D_{\rm A}(z)$ reconstructions, $\mathcal S$ contains only the survey being fitted, with 16 measurements for SDSS or six for DESI.

\begin{figure}[!htbp]
    \centering
    \includegraphics[width=0.98\linewidth]{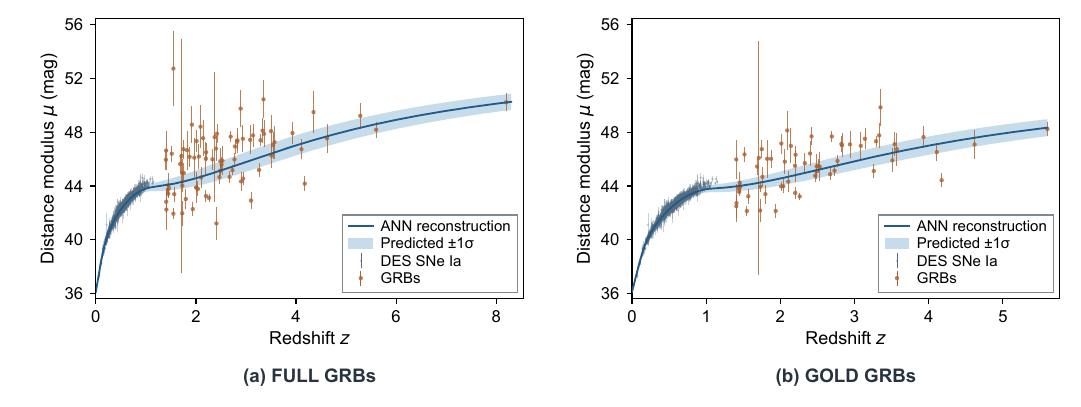}
    \caption{Reconstruction of distance moduli from DES Dovekie SNe and Fermi-GBM GRBs. 
    Points and error bars show the measured distance moduli and their $1\sigma$ uncertainties with the 1,541 DES SNe~Ia with distance-modulus uncertainties less than $1~\mathrm{mag}$ combined with the FULL sample at $1.4 \leq z \leq 8.2$ and GOLD sample at $1.4 \leq z \leq 5.6$.
    Solid curves show the predicted distance moduli $\mu(z)$ reconstructed by the ANN with the predicted $1\sigma$ uncertainties.}
    \label{fig:mu_reconstruction}
\end{figure}

For reconstructions of $D_{\rm L}(z)$ from DES Dovekie of 1541 SNe with distance-modulus uncertainties less than $1~\mathrm{mag}$ and Fermi-GBM GRBs with the FULL sample at $1.4 \leq z \leq 8.2$ and GOLD sample at $1.4 \leq z \leq 5.6$, we show the distance moduli and uncertainties  reconstructed by ANN 
in Figure~\ref{fig:mu_reconstruction}. 

For reconstructions of $D_{\rm A}(z)$ with the BAO data, the uncertainty in the observed angular scale is converted 
before evaluating $D_{\rm A}$.
For SDSS data, assuming independent uncertainties in $\theta^{\rm rad}$ and $\rd$, 
\begin{equation}
    \sigma_{D_{\rm A},{\rm SDSS}}^2(z)
    =
    D_{\rm A}^2(z)
    \left[
    \left(
    \frac{\sigma_{\theta}^{\rm rad}(z)}
    {\theta^{\rm rad}(z)}
    \right)^2
    +
    \left(
    \frac{\sigma_{\rd}}
    {\rd}
    \right)^2
    \right] .
    \label{eq:sigma_da_sdss}
\end{equation}
For DESI data, the measured quantity is $D_{\rm M}/\rd$.
Treating the measurement and the sound-horizon calibration as independent, we propagate their uncertainties through Eq.~(\ref{eq:dm_to_da}) to obtain
\begin{equation}
    \sigma_{D_{\rm A},{\rm DESI}}^2(z)
    =
    \left[
    \frac{D_{\rm M}(z)/\rd}
    {1+z}
    \right]^2
    \sigma_{\rd}^2
    +
    \left[
    \frac{\rd}{1+z}
    \right]^2
    \sigma_{D_{\rm M}/\rd}^2(z).
    \label{eq:sigma_da_desi}
\end{equation}
The two terms account for uncertainties in $\rd$ and $D_{\rm M}/\rd$, respectively.
The observational variances in Eqs.~(\ref{eq:sigma_da_sdss}) and~(\ref{eq:sigma_da_desi}) enter both the $\chi^2$ and KL terms in the BAO fits. 

\begin{figure}[!htbp]
    \centering
    \includegraphics[width=0.98\linewidth]{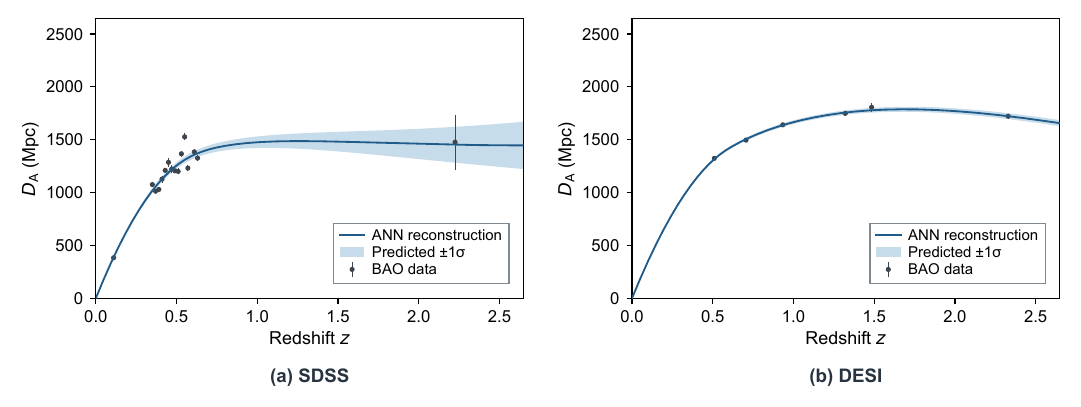}
    \caption{Reconstruction of angular diameter distances from SDSS and DESI DR2 BAO.
    Error bars show the propagated $1\sigma$ measurement uncertainties with 16 SDSS measurements and six DESI DR2 measurements.
    Solid curves show the ANN mean $D_{\rm A}(z)$ and shading marks the predicted pointwise $1\sigma$ bands.}
    \label{fig:da_reconstruction}
\end{figure}

Figure~\ref{fig:da_reconstruction} shows the $D_{\rm A}(z)$ reconstructions from the minimum-loss checkpoints for both surveys.
For the highest effective BAO redshifts of $2.225$ for SDSS and $2.330$ for DESI DR2, we reconstruct $D_{\rm A}$  at $z\sim2.6$.
We convert 16 SDSS angular scales and six DESI distance ratios to $D_{\rm A}(z)$. 
Most SDSS points lie at $0.35\lesssim z\lesssim0.63$, leaving the reconstruction weakly constrained in the gaps at higher redshifts.
Both fits enforce $D_{\rm A}(0)=0$. Near $z=0$, the small denominator in Eq.~(\ref{eq:eta_definition}) makes $\eta(z)$ sensitive to small changes in $D_{\rm A}$.

\FloatBarrier

\section{Non-parametric DDR test}
\label{ddr_test}
We evaluate the FULL and GOLD luminosity-distance reconstructions combining the $D_{\rm A}(z)$ reconstruction 
with $\rd=147.09\pm0.26~{\rm Mpc}$ from the Planck 2018 cosmological-parameter results \cite{Planck20} for Non-parametric DDR test.
We convert the reconstructed $\mu(z)$ to $D_{\rm L}(z)$ using Eq.~(\ref{eq:mu_to_dl}).
The 
propagation of the ANN-predicted standard deviation $\sigma_{\mu}(z)$ gives the luminosity-distance uncertainty for the DDR test,
\begin{equation}
    \sigma_{D_{\rm L}}^2(z)
    =
    \left[
    \frac{\ln 10}{5}D_{\rm L}(z)
    \right]^2
    \sigma_\mu^2(z).
    \label{eq:sigma_dl}
\end{equation}
For the DDR test, we use the pointwise standard deviation $\sigma_{D_{\rm A}}(z)$ predicted by the fitted ANN.
The uncertainty band is obtained by propagating the independent $D_{\rm L}$ and $D_{\rm A}$ reconstruction uncertainties as
\begin{equation}
    \sigma_{\eta}^2(z)
    =
    \eta^2(z)
    \left[
    \left(\frac{\sigma_{D_{\rm L}}(z)}{D_{\rm L}(z)}\right)^2
    +
    \left(\frac{\sigma_{D_{\rm A}}(z)}{D_{\rm A}(z)}\right)^2
    \right].
    \label{eq:eta_error}
\end{equation}

%

\begin{figure}[!htbp]
    \centering
    \includegraphics[width=1\linewidth]{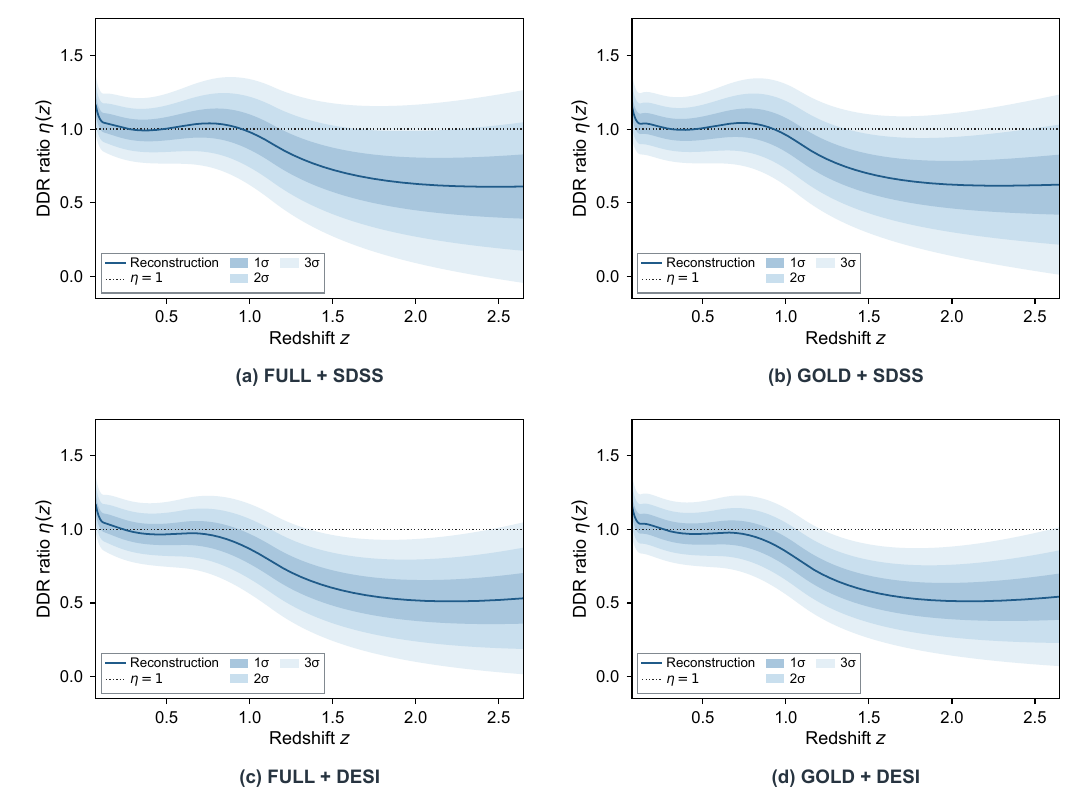}
    \caption{Non-parametric test of the cosmic DDR for DES Dovekie SNe~Ia combined with the FULL and GOLD GRB samples, and SDSS or DESI DR2 BAO measurements.
    Solid curves represent the reconstructed $\eta(z)$, and shaded regions indicate the propagated pointwise $1\sigma$, $2\sigma$ and $3\sigma$ uncertainty bands. 
    The dotted line denotes the standard DDR prediction, $\eta=1$.}
    \label{fig:ddr_full_gold}
\end{figure}

Figure~\ref{fig:ddr_full_gold} shows non-parametric test of the cosmic DDR for DES Dovekie SNe~Ia and the FULL/GOLD GRB samples combined with SDSS or DESI DR2 BAO measurements. 
We find that the upper edge of the propagated pointwise $3\sigma$ band falls below $\eta=1$ over parts of the redshift range at $1.36 \lesssim z\lesssim 2.45$ and $1.21 \lesssim z\lesssim 2.59$ for DES and FULL/GOLD samples combined with DESI; however, $\eta=1$ throughout the plotted range above $z=1$ for the DES and FULL/GOLD samples combined with SDSS.

Our non-parametric DDR diagnostics based on SNe Ia+GRBs and DESI differ from those reported by \citet{Avila2025Universe}, who found no significant DDR deviation within $2\sigma$ over the redshift range using Gaussian processes and combined galaxy clusters, SDSS and DESI with the Pantheon+ sample and quasar luminosity distances.
\citet{Wang24} combined Pantheon SNe Ia and transverse BAO measurements using non-parametric and parametric methods, showing that specific priors on $M_{\rm B}$ and the sound-horizon scale can bias the DDR test, while their calibration-marginalized result was consistent with the DDR at $1\sigma$.
\citet{JiangWangYang2026CDDR} combined cosmic chronometers, BAO measurements and three SNe~Ia compilations to test the DDR independently of the sound horizon.
They found that the CC+BAO+DES-Dovekie combination was consistent with the DDR within $1\sigma$ over most of the redshift range.
The differences at high redshift may reflect the choice of distance probes, reconstruction methods and sound-horizon calibration.
The observed departures therefore require further investigation before a robust violation of the DDR can be established.

\FloatBarrier
\section{Conclusions}
\label{sec:discussion}

In this work, we test the cosmic DDR with a non-parametric method 
by using ANN reconstructions of LD  
with 
the DES Dovekie, 15 years of the Fermi-GBM compilation at high-redshift and ADDs from 
BAO samples with SDSS and DESI DR2 measurements.
With DES+Fermi+DESI, we find significant DDR deviation within $3\sigma$ over the redshift range at $1.36 \lesssim z\lesssim 2.45$ and $1.21 \lesssim z\lesssim 2.59$ for DES and FULL/GOLD samples combined with DESI; however,  with DES+Fermi+SDSS we find no significant DDR deviation within $3\sigma$ over the redshift range.
These features motivate a careful treatment of reconstruction uncertainty and sparse angular-diameter-distance data when applying neural networks to model-independent DDR tests.
The luminosity-distance reconstruction is constrained by the FULL and GOLD GRB samples, while the angular-diameter-distance reconstruction is constrained by sparse BAO data. Therefore, the trend in reconstructions of $\eta(z)$ is sensitive to both the GRB calibration and the BAO reconstruction, and should not be interpreted as a physical deviation without further quantification.

In summary, the DES Dovekie+FULL/GOLD GRB luminosity-distance reconstructions and the SDSS and DESI angular-diameter-distance reconstructions give a conservative non-parametric DDR test. The results are broadly consistent with the standard relation; however, we find significant DDR deviation within $3\sigma$ over the redshift range at $1.3 \lesssim z\lesssim 2.5$. More quantitative constraints should focus on redshift intervals where both distance sectors are well constrained and should account explicitly for boundary behavior, high-redshift sparsity, and the task-specific training protocol.

\section*{Acknowledgments}
We thank 
Ziyan Zhu, Jingyi Zhang for kind help and discussions. 
This project was supported by the Guizhou Provincial Science and Technology Foundation: 
QKHJC-ZK[2024] general 443 and QKHPT ZSYS [2025] 004.

\section*{Data availability}

The data and code used in this analysis will be made available on request.

\makeatletter
\immediate\write\@auxout{\string\citation{REVTEX41Control}}
\makeatother
\bibliography{ref-1220}

\end{document}